\PassOptionsToPackage{dvipdfmx}{graphicx}
\documentclass[preprintnumbers,3p,12pt]{elsarticle}

\usepackage{amsmath,amssymb}
\usepackage{mathtools,color}
\usepackage{bm}
\usepackage{graphicx}
\usepackage{MnSymbol}
\usepackage{url}
\biboptions{sort&compress}

\usepackage[colorlinks=true,
            linkcolor=blue,
            citecolor=blue,
            urlcolor=blue]{hyperref}

\hypersetup{
    pdfborder={0 0 0}
}

\newcommand{\msbar}{\overline{\rm MS}}

\newcommand{\bea}{\begin{eqnarray}}
\newcommand{\eea}{\end{eqnarray}}
\newcommand{\simgt}{\hbox{ \raise3pt\hbox to 0pt{$>$}\raise-3pt\hbox{$\sim$} }}
\newcommand{\simlt}{\hbox{ \raise3pt\hbox to 0pt{$<$}\raise-3pt\hbox{$\sim$} }}

\newcommand{\be}{\begin{equation}}
\newcommand{\ee}{\end{equation}}

\journal{Physics Letters B}

\begin{document}

\begin{flushright}
    \normalsize  TU--1333 
\end{flushright}

\begin{frontmatter}

\title{Toponium resonance effects in $gg \to \gamma Z$}
\author{Yuichiro Kiyo}
\address{
Department of Physics, Juntendo University, Inzai, Chiba 270-1695, Japan
}%
\author{Dan Kondo}
\address{
.Physics Department, Technion - Israel Institute of Technology , Haifa 3200003, Israel
}%
\author{Yukinari Sumino}
 \address{Department of Physics, Tohoku University,
Sendai, 980--8578 Japan
}

\begin{abstract}
\small
We provide a theoretical basis for including the toponium resonance effects in 
the process $gg \to \gamma Z$
at hadron colliders.
We calculate the amplitude for this process for the c.m.\ energies
in the $t\bar{t}$ threshold region.
The amplitude includes the leading-order 
Coulomb enhancement effects together with the effects 
from the next-to-leading order corrections in the QCD potential.
We also study some basic features of the toponium resonance effects in this process,
including the role of the $Z$-boson polarizations, as well as
the potential for top-quark mass determination.
\end{abstract}

\end{frontmatter}


Recent reports on the observation of toponium-like events from the 
\textcolor{black}{
CMS~\cite{CMS:2020,CMS:2025kzt,CMS:2026ani} and ATLAS~\cite{ATLAS:2026dbe}} groups
at the LHC have
opened up a new possibility of studying properties of
the toponium resonance(s) at hadron colliders.
In fact, there have appeared a number of studies aiming at establishing a toponium
signal and
revealing properties
of the toponium resonances.
It is expected that $J^{PC}=0^{-+}$ ($L=S=0$) color-singlet toponium resonance
states are mainly produced in the threshold region of $t\bar{t}$ pair production
via gluon-gluon 
\textcolor{black}{
fusion~\cite{Fadin:1990wx,Catani:1996yz,Hagiwara:2008df,Kiyo:2008bv,Sumino:2010bv,Fuks:2021xje,Aguilar-Saavedra:2024mnm,Fuks:2024yjj,Garzelli:2024uhe,Bai:2025buy,Fuks:2025toq,Fuks:2025wtq,Antozzi:2026vdi,Garzelli:2026ctb,Nason:2025hix}.}
Among other studies, the study of the process
$gg \to \gamma\gamma$ in the region of the $\gamma\gamma$ invariant mass close
to twice the top quark mass $2 m_t$ is unique \cite{Kawabata:2016aya}, in that
the contribution of the toponium resonance can be probed through the
top-quark loop in the intermediate state, while reconstruction of the final state is free from
contamination from low energy QCD, such as dependence on hadronization models.
In fact it has been proposed to use this process to measure a theoretically
well-defined top quark short-distance mass, since
the intermediate top-quark loop in the $t\bar{t}$ threshold region causes a \textcolor{black}{characteristic} bump or
kink in the $\gamma\gamma$ invariant mass distribution, 
from which in principle the toponium resonance position can be extracted accurately.
Although it requires huge statistics and careful studies of various systematic uncertainties, 
it is a possibility worth
pursuing seriously because of its basic theoretical cleanness.

In this paper, based on a similar idea, we present a calculation of the amplitude for
$gg \to \gamma Z$ valid in the region of its partonic c.m.\ energy close to the $t\bar{t}$ threshold.
We present the formulas necessary to calculate the amplitude, as well as
numerical tables such that they can be useful as a reference in the implementation of the 
amplitude in MC studies.
For readers' convenience, we also provide similar tables for the $gg \to \gamma \gamma$ amplitude.
Furthermore, we provide a program for calculating the non-relativistic Green function
essential for inclusion of the Coulomb enhancement effects in the amplitude.
Since there is no publicly available MC event generator including these effects for the
$gg \to \gamma Z$ or $gg\to\gamma \gamma$ process so far, it can be a useful
step towards construction
of such MC simulators.
(The only available MC generators including the toponium resonance effects are those
for the $t\bar{t}$ final states with subsequent decays of individual $t$ and $\bar{t}$.)\footnote{
See, however, {\it Note added} at the end of this paper.
}
It is the purpose of this paper to provide a necessary theoretical basis for such an analysis.
Furthermore, we elucidate some important basic theoretical aspects of the toponium effects
on the $gg\to \gamma Z$ process.
It is beyond the scope of the current paper to perform an analysis incorporating realistic
experimental conditions.

The present work extends the threshold analysis of $gg\to\gamma\gamma$ to the $gg\to\gamma Z$ 
channel. 
In contrast to the $\gamma\gamma$ final state, the polarization of the $Z$ boson can be reconstructed
from the angular distribution of 
its decay into a lepton pair or two jets, which provides additional information on the intermediate
toponium resonance (although a careful study is needed to 
see if the $\gamma+$2-jet mode has a sufficient resolution to detect the toponium signature).
In addition to providing the corresponding threshold amplitude, we investigate the polarization structure of the 
$Z$ boson. 
We present the helicity amplitudes, which may be useful for future phenomenological studies.
\medbreak

The $gg \to \gamma Z$ process is generated at the leading order (LO)
via one-loop diagrams with light-quark ($q=u,d,s,c,b$) loops and also with 
a top-quark loop.
\bea
M^{\rm (1\,loop)}({gg\to\gamma Z})=\sum_{q} M_q^{\rm (1\,loop)} + M_t^{\rm (1\,loop)}
\,.
\label{eq:gg2AZ-1loop}
\eea
With today's technology, it is easy to generate this amplitude using
publicly available calculational tools such as 
\texttt{Madgraph5$\_$aMC@NLO}~\cite{Alwall:2014hca,Hirschi:2015iia}, 
\texttt{OpenLoops}~\cite{Cascioli:2012,Buccioni:2019sur}, \texttt{FormCalc}~\cite{Hahn:1998yk}, 
\texttt{Recola}~\cite{Actis:2016mpe,Denner:2017wsf} and \texttt{GoSam}~\cite{Cullen:2011ac,GoSam:2014iqq}.
In the region of the partonic c.m.\ energy
(or $\gamma Z$ invariant mass) near the $t\bar{t}$ threshold, $\sqrt{\hat{s}}=M_{\gamma Z} \approx 2 m_t$, 
there is an important effect which modifies eq.~\eqref{eq:gg2AZ-1loop}.
It is the multiple exchange of Coulomb gluons between $t$ and $\bar{t}$, 
which generates the toponium resonance poles in the
top-loop amplitude.
Let us explain how the amplitude is modified in steps.

In the context of the expansion-by-regions technique \cite{Beneke:1997zp},
the top-loop amplitude can be expressed as the sum of the
contribution from the hard region and that from the potential region:
\bea
M_t^{\rm (1\,loop)} = M_{t,{\rm hard}}^{\rm (1\,loop)} + M_{t,{\rm pot}}^{\rm (1\,loop)}
\,.
\eea
The hard contribution arises from the region of the top-quark loop momentum $l^0,|\vec{l}| \sim m_t$, 
while the potential contribution arises from the region
$l^0\sim m_t \beta^2$, $|\vec{l}|\sim m_t \beta$, where
$\beta$ denotes the velocity of $t$ or $\bar{t}$ in the c.m.\ frame.

In the $t\bar{t}$ threshold region where $\beta \sim \alpha_s$, 
higher-loop diagrams with multiple Coulomb-gluon exchanges
between $t$ and $\bar{t}$ are enhanced by the Coulomb singularities $\sim (\alpha_s/\beta)^n$
and should be resummed.
This is achieved by replacing the potential contribution $M_{t,{\rm pot}}^{\rm (1\,loop)}$ by
the one including the Coulomb enhancement, 
calculated in a non-relativistic effective field theory (EFT), such as
NRQCD or pNRQCD:
\bea
 M_{t,{\rm pot}}^{\rm (1\,loop)} \to M_{t,{\rm EFT}}^{\rm Coulomb}
 \,.
 \label{eq:repl-pot-contr}
\eea
The right-hand side is given by the Standard Model (SM) parameters
and by the Green function of the non-relativistic Schr\"odinger equation
as follows.
\bea
M_{t,{\rm EFT}}^{\rm Coulomb}
= \frac{g_s^2}{m_t^2}\,
C_{\gamma Z}\cdot \overline{G}(\vec{0};E)
\label{eq:M_t,EFT-Coulomb}
\,.
\eea
The Wilson coefficient for the coupling of toponium $S$-wave states to $\gamma Z$ is given by
\bea
&&
C_{\gamma Z} = e\, Q_t \, g_Z \, v_t 
\, \delta_{{\lambda_1}{\lambda_2}}\,\delta_{{\lambda_3}{\lambda_4}}
\,, 
\eea
where $\lambda_{1,2}$ denote the helicities of the initial-state gluons, and 
$\lambda_{3}$ and $\lambda_{4}$ denote the helicities of the photon and $Z$-boson,
respectively.
The overall phase of the amplitude for each helicity combination depends on the convention
adopted for the external helicity states.
The coupling constants are defined by
\bea
e=\sqrt{4\pi \alpha},~ 
g_s=\sqrt{4\pi\alpha_s(m_t)},~
Q_t=\frac{2}{3},~
v_t=1-\frac{8}{3}\sin^2\theta_W,~
g_Z=\frac{\sqrt{4\pi \alpha_{G_F}}}{4\cos\theta_W\sin\theta_W}
\,.
\eea
$m_t$ denotes the pole mass of the top quark, $\alpha$ is the fine structure constant,
$\alpha_s(\mu)$ is the strong coupling constant renormalized in the
$\msbar$ scheme at the renormalization scale $\mu$,
and $\theta_W$ denotes the Weinberg angle.
$\alpha_{G_F}$ is the electro-magnetic coupling $\alpha$ renormalized 
in the $G_F$ scheme.

The Green function is defined by
\bea
\left[
\left\{ -\frac{\nabla^2}{m_t}+V_{\rm QCD}(r) \right\}
-(E + i\Gamma_t)
\right]
G(\vec{x};E) = \delta^3(\vec{x})
\,.
\label{eq:def-Green-fn}
\eea
We use the next-to-leading order (NLO) QCD potential~\cite{Fischler:1977yf,Billoire:1979ih}, which reads
\bea
V_{\rm QCD}(r)=-C_F\frac{\alpha_s(\mu_B)}{r}
\left[
1+ \frac{\alpha_s(\mu_B)}{4\pi}\left\{2\beta_0[\log(\mu_Br)+\gamma_E]+a_1\right\}
\right]
\,,
~~~~~r=|\vec{x}|\,,
\eea
with
\bea
\beta_0= \frac{11}{3}C_A - \frac{2}{3}n_l,~~~
a_1=\frac{31}{9}C_A-\frac{10}{9}n_l
\,.
\eea
$C_F=4/3$ and $C_A=3$ denote the color factors,
$n_l$ denotes the number of light-quark flavors, and $\gamma_E=0.5772...$ denotes the Euler constant.
The QCD potential is renormalization group invariant, and we evaluate it with
$n_l=5$ at the Bohr scale $\mu_B$.
 The partonic c.m.\ energy measured from the $t\bar{t}$ threshold
 is denoted by
 $E=\sqrt{\hat{s}}-2m_t=M_{\gamma Z}-2m_t$,
and $\Gamma_t$ is the decay width of the top quark.

The Green function is divergent as $|\vec{x}|\to 0$ and we subtract the divergence
in the $\msbar$ scheme.
The asymptotic form of $G(\vec{x};E)$ as  $|\vec{x}|\to 0$ is given by
\bea
&&
G(\vec{x};E) \sim \frac{C_F\alpha_s(\mu_B) m_t^2}{4\pi}
\left[
\frac{1}{z}+A_2\log^2 z + A_1\log z + A_0 + O(z\cdot \log^n z)
\right]\,,
\\ &&
z=C_F\alpha_s(\mu_B)m_t |\vec{x}| \,,
\eea
and the renormalized Green function reads
\bea
\overline{G}(\vec{0};E)=
\frac{C_F\alpha_s(\mu_B) m_t^2}{4\pi}
\left[
A_0-
\frac{1}{2}+\gamma_E+\log\left(\frac{\mu_B}{C_F\alpha_s(\mu_B)m_t}\right)
\right]
\,.
\eea
The constants $A_0,A_1,A_2$ are determined by solving the
Schr\"odinger equation \eqref{eq:def-Green-fn} numerically.
The renormalized Green function at the origin $\overline{G}(0;E)$
depends on the subtraction scheme, and we define the subtraction constant  by the LO $\msbar$ scheme~\cite{Kiyo:2010,Beneke:2013jia,Beneke:2024sfa}.
This scheme dependence is of order $\alpha_s^2$ in the helicity amplitude of eq.~\eqref{eq:M_t,EFT-Coulomb}.
Therefore, this scheme dependence cancels when the matching is performed consistently
with the corresponding two-loop helicity amplitude.
\textcolor{black}{
The required two-loop calculation is not yet available, and
this ambiguity affects the result at the NLO Coulomb-resummed approximation.}\footnote{
For the NLO matching in the $gg\to \gamma\gamma$ channel, see ref.~\cite{Chen:2020}
}

The left-hand side of eq.~\eqref{eq:repl-pot-contr}, 
$ M_{t,{\rm pot}}^{\rm (1\,loop)}$,
is obtained from $\overline{G}(\vec{0};E)$ by setting $V_{\rm QCD}(r)$ to zero:
\bea
M_{t,{\rm pot}}^{\rm (1\,loop)}
= \frac{g_s^2}{m_t^2}\,
C_{\gamma Z}\cdot
\left(\frac{i m_t}{4\pi}\,\sqrt{m_t(E+i\Gamma_t)} \right)
\,.
\label{eq:M_t,pot-1loop}
\eea

Hence, in summary, the $gg\to\gamma Z$ amplitude including the toponium resonance
effects is obtained by replacing 
the 1-loop amplitude as
\bea
&&
~~~
M^{\rm (1\,loop)}({gg\to\gamma Z})
\nonumber \\ &&
\to
M^{(t\bar{t}\,{\rm thre})}({gg\to\gamma Z})
=
M^{\rm (1\,loop)}({gg\to\gamma Z})
+\left[ M_{t,{\rm EFT}}^{\rm Coulomb}
-  M_{t,{\rm pot}}^{\rm (1\,loop)}\right]
\,.
\label{eq:threshold-amplitude}
\eea
The first term on the right-hand side
contains the full one-loop amplitude, including the non-resonant contributions. 
The term in square brackets replaces the one-loop potential-region contribution by its 
Coulomb-resummed counterpart. 
The subtraction of $M_{t,{\rm pot}}^{\rm (1\,loop)}$ 
is therefore essential to avoid double counting the leading potential contribution.
This amplitude includes the leading Coulomb-resummed effects 
in the expansion of $\alpha_s(\sim\beta)$ close to
the $t\bar{t}$ threshold, as well as some of the important NLO effects.
Namely, we resum the Coulomb interaction and include the NLO QCD correction to the 
non-relativistic potential. 
The hard matching coefficient is kept at its LO. 
Accordingly, the result should be regarded as a threshold-improved prediction rather than 
a complete NLO threshold prediction.

We examine the $\gamma Z$ invariant mass distribution $d\sigma/dM_{\gamma Z}$.
Here and hereafter, we use the following input parameters for our numerical studies:
$\alpha_s(m_t)=0.108$, $\mu_B=30$~GeV and $\alpha_s(\mu_B)=0.142$ 
(these values correspond to $\alpha_s(M_Z)=0.118$),
$m_t=172.5$~GeV, $\Gamma_t=1.4$~GeV, $\alpha=1/137$, $\alpha_{G_F}=1/132.234$, $\sin^2\theta_W=0.2229$, $M_Z=91.19$~GeV~\cite{ParticleDataGroup:2020ssz}.
We include the top quark width in $M^{\rm (1\,loop)}({gg\to\gamma Z})$
of eq.~\eqref{eq:threshold-amplitude} in the complex mass scheme.

\begin{figure}
\begin{center}
\includegraphics[width=10cm]{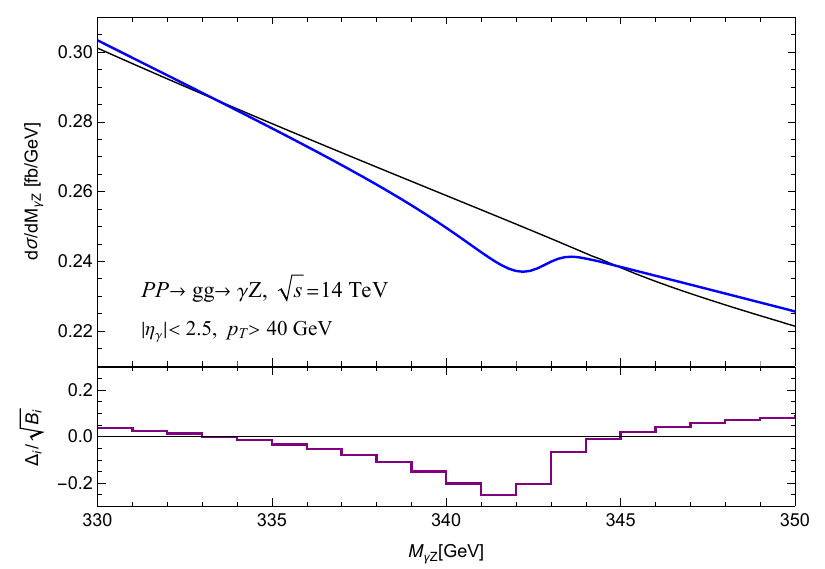}
\end{center}
\caption{\small 
$\gamma Z$ invariant mass distribution $d\sigma(pp\to gg\to \gamma Z)/dM_{\gamma Z}$
near the $t\bar{t}$ threshold. 
 [Upper panel]
The black line shows $d\sigma/dM_{\gamma Z}$ calculated in the one-loop approximation,
while the blue line shows the result including Coulomb-gluon exchange effects.
[Lower panel] $\Delta_i/\sqrt{B_i}$ in each 1-GeV invariant mass bin, where
$\Delta_i=\mathcal{L}\times (\Delta \sigma_i^C-\Delta \sigma_i^{1L})$ is
the difference between the expected event numbers in the $i$-th bin with and
without Coulomb-gluon exchange effects, and $B_i$ is the expected number of background events.
An integrated luminosity of $\mathcal{L}=3~{\rm ab}^{-1}$ is assumed for the 
HL-LHC.} 
\label{Fig:gamma-Z-InvMassDistr}
\end{figure}

In the region of the $\gamma Z$ invariant mass near the $t\bar{t}$ threshold,
$M_{\gamma Z} \approx 2 m_t$,  the light-quark-loop amplitude is dominant over the top-quark-loop amplitude.
Therefore, the toponium signature shows up in the cross sections practically as interference
effects between the light-quark-loop amplitude and the top-quark-loop amplitude.
This effect produces a kink in the $\gamma Z$ invariant mass distribution close to the $1S$ peak position
of the toponium resonance, a feature similar to the $gg\to\gamma\gamma$
case.
Fig.~\ref{Fig:gamma-Z-InvMassDistr} 
shows the distribution after convolution with
the parton distribution function (PDF) at LHC $\sqrt{s}=14$~TeV~\cite{Hagiwara:2008df,Kiyo:2008bv}.\footnote{
We set the renormalization scale and factorization scale as $\mu_R=\mu_F=m_t$.
}
We use the CT14 NLO PDF set~\cite{Dulat:2016}
and impose the cuts $|\eta_\gamma|<2.5$ and $(p_\gamma)_T>40$~GeV.
Both distributions calculated from 
$M^{(t\bar{t}\,{\rm thre})}({gg\to\gamma Z})$
and
$M^{\rm (1\,loop)}({gg\to\gamma Z})$
are shown.
The cross section corresponds to roughly 700 events per $\Delta M_{\gamma Z}=1$~GeV
around $M_{\gamma Z} = 2 m_t$
for an integrated luminosity of 3~ab$^{-1}$.
The event yields  are provided to illustrate the potential size of the signal and should not be 
interpreted as expected observed event yields. 
In particular, branching fractions of the $Z$ boson,
effects of initial-state radiation, and detector effects are not included.

Let us briefly explain how this kink shape arises, and what kind of information different from the
well-known $e^+e^-\to t\bar{t}$ and $gg\to t\bar{t}$ threshold cross sections it carries.
Due to the large decay width of the top quark, only a broad $1S$
resonance structure is visible in the Green function $\overline{G}(0;E)$.
This can be approximated as $\sim - \frac{|\psi_{1S}(0)|^2}{E-E_{1S}+i\Gamma_t}$ in the vicinity of the $1S$
resonance position, which is roughly 2~GeV below the $t\bar{t}$ threshold $2m_t$.
Taking into account 
the proper relative phase to the light-quark-loop amplitude, the interference term 
$\sim 2 {\rm Re}\,[(\sum M_q)^* M_t]$
picks up mainly the
real part of the Green function.
It behaves as a single kink 
(or bump) $\sim \frac{E-E_{1S}}{(E-E_{1S})^2+\Gamma_t^2}$
which adds on top of the structureless smooth background distribution coming from
the light-quark-loop amplitude squared $\sim |\sum M_q|^2$.
This behavior produces the distribution shape shown in Fig.~\ref{Fig:gamma-Z-InvMassDistr}.
On the other hand, the $t\bar{t}$ invariant mass distribution of 
$e^+e^- (gg) \to t\bar{t}$ is proportional to ${\rm Im}\,G(0;E) [= {\rm Im}\,\overline{G}(0;E)]$
due to the optical theorem, which behaves as a single peak
$\sim \frac{\Gamma_t}{(E-E_{1S})^2+\Gamma_t^2}$~\cite{Hagiwara:2008df,Kiyo:2008bv}.
In particular, the $1S$ peak position $E_{1S}$ in the $M_{\gamma Z}$ distribution is
around the center of the kink rather than the position of the bump peak.

\begin{figure}[t]
\begin{center}
\includegraphics[width=10cm]{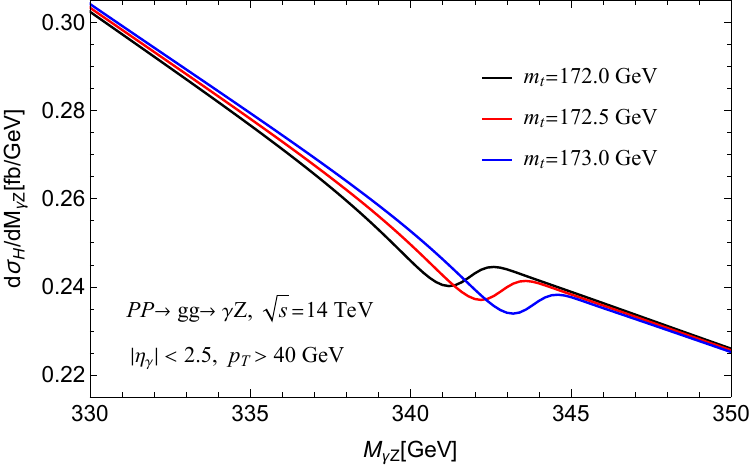}
\end{center}
\caption{\small
$\gamma Z$ invariant mass distributions for $pp\to gg\to \gamma Z$ for $m_t=172.0, 172.5 , 173.0~{\rm GeV}$. }
\label{Fig:gamma-Z-InvMassDist-MtDep}
\end{figure}


Thus, the $M_{\gamma Z}$ distribution probes mainly the real part of the Green function
whereas the threshold cross section of $e^+e^- (gg) \to t\bar{t}$
probes the imaginary part, providing complementary information.\footnote{
We note that the real part of the Green function can also be probed from various
differential distributions in the $e^+e^- (gg) \to t\bar{t}$ process~\cite{Sumino:1992ai,Jezabek:1992np,Sumino:2010bv}.
} 
Fig.~\ref{Fig:gamma-Z-InvMassDist-MtDep} 
shows the $M_{\gamma Z}$ distribution when we change the input top quark mass 
by 0 and
$\pm 0.5$~GeV.
We clearly see that the kink position is correlated with the top quark mass as expected.

The threshold structure in the $M_{\gamma Z}$ distribution is sensitive to the top-quark mass. 
The present study, however, is intended to provide a theoretical description and numerical ingredients 
for future phenomenological analyses; it does not perform a realistic mass extraction. 
A quantitative assessment of the achievable precision will require, among other ingredients, 
a treatment of the relevant backgrounds, detector effects, and experimental selection criteria.

\begin{figure}
\begin{center}
\includegraphics[width=10cm]{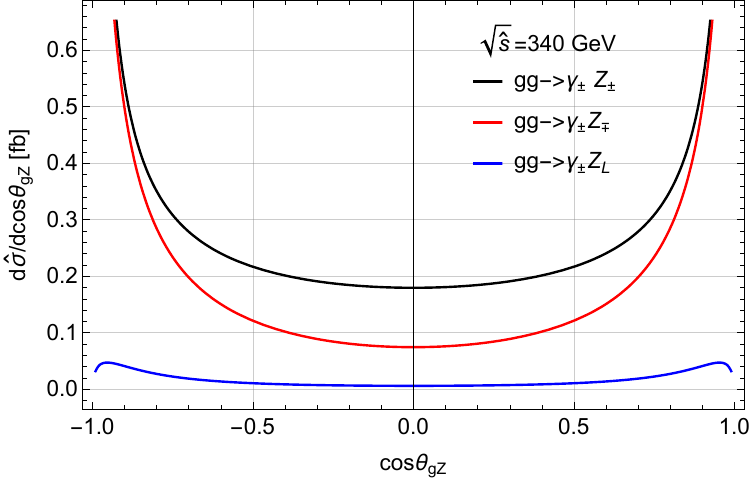}
\end{center}
\caption{\small 
$\cos\theta_{g Z}$ distribution in the c.m.\ frame
for each $\gamma Z$ helicity combination. 
Note that, while in principle the blue distribution can be separately measured,
only the sum of the red and black distributions can be measured,
since the photon polarization is not assumed to be measured.
}
\label{Fig:CosTheta_gZ-Distr-EachHel}
\end{figure}

\begin{figure}
\begin{center}
\includegraphics[width=10cm]{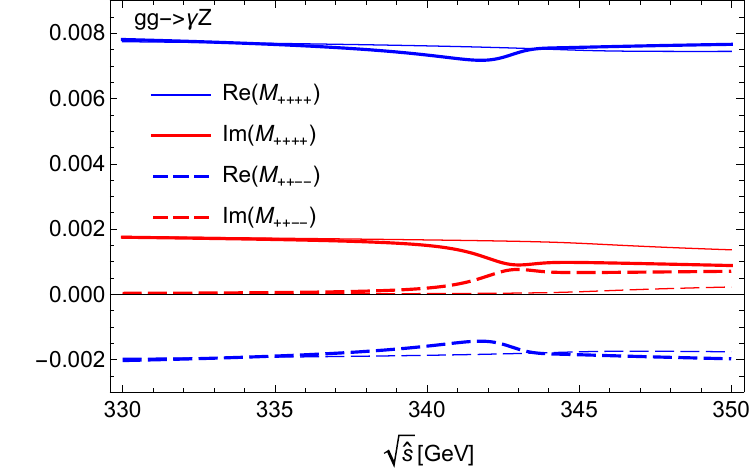}
\end{center}
\caption{\small 
$\sqrt{\hat{s}}=M_{\gamma Z}$ dependence of
the amplitude at $\cos\theta_{gZ}=0$ for each $\gamma Z$ helicity combination.
Thick (thin) lines are calculated with (without) toponium effects.
}
\label{Fig:HelicityAmp-gamma-Z-invmass-dep}
\end{figure}

Next we examine the $\cos\theta_{g Z}$ distribution in the c.m.\ frame
for each $\gamma Z$ helicity combination. 
See Fig.~\ref{Fig:CosTheta_gZ-Distr-EachHel}.
We can see that the different helicity combinations produce different
$\cos\theta_{g Z}$ distributions.
In particular, production of a transverse $Z$ boson  ($Z_{\pm}$)  is
strongly enhanced in the forward and backward directions,
whereas production of a longitudinal $Z$ boson ($Z_L$) is not
enhanced in those directions.
Moreover, the $Z_L$ production rate is fairly small in all directions compared
to the $Z_{\pm}$ production. 

\textcolor{black}{
The decay of the spin-zero toponium $1S$ resonance into
$\gamma Z_L$ is forbidden by angular momentum conservation,
since $\gamma$ is always transverse.}
On the other hand, the light-quark-loop amplitude for
$\gamma Z_L$ production is small but non-zero.
Hence, in principle this can be a discriminator for the toponium and non-resonant amplitudes.
If the origin of the kink distribution is consistent with only-$Z_{\pm}$ production,
namely if the rapid variation of the cross section is fully explained by variation of $Z_{\pm}$ production rate
alone,
it can be a consistency check.
Note that the different polarizations of $Z$ boson can be decomposed 
both using the $\cos\theta_{gZ}$ distribution
and the distribution of $Z$ decay products.

Fig.~\ref{Fig:HelicityAmp-gamma-Z-invmass-dep} 
shows the $M_{\gamma Z}$ dependence of
the amplitude at $\cos\theta_{gZ}=0$ for each $\gamma Z$ helicity combination.
Only those helicity combinations which give non-zero toponium
amplitudes are shown.


In order to give an idea of the accuracy for the top mass determination using the $gg \to \gamma Z$ process
in relation to the $gg \to \gamma \gamma$ process, we make a brief analysis assuming
an ideal setting.
In the invariant mass range $330~\mathrm{GeV}\leq M_{\gamma Z}\leq350~\mathrm{GeV}$, the cross sections for the signal and background processes are $\sigma_{gg\to\gamma Z}\simeq5.1~\mathrm{fb}$ and 
$\sigma_{q\bar q\to\gamma Z}\simeq167~\mathrm{fb}$, respectively. These values are obtained by convoluting the partonic cross sections with the CT14 NLO PDF at a proton-proton center-of-mass energy of $\sqrt{s}=14~\mathrm{TeV}$, imposing the kinematic cuts $|\eta_\gamma|<2.5$ and $p_T>40~\mathrm{GeV}$.

The tree-level background distribution decreases smoothly from approximately $9.4~\mathrm{fb/GeV}$ at $M_{\gamma Z}=330~\mathrm{GeV}$ to $7.5~\mathrm{fb/GeV}$ at $M_{\gamma Z}=350~\mathrm{GeV}$. In contrast, the signal distribution incorporating the Green function correction exhibits a characteristic threshold structure in the region $340~\mathrm{GeV}\leq M_{\gamma Z}\leq345~\mathrm{GeV}$, as we saw in
Fig.~\ref{Fig:gamma-Z-InvMassDist-MtDep} 
for the gluon-fusion process at the LHC for 
the three values of the top-quark mass, $m_t=172.0$, $172.5$, and $173.0~\mathrm{GeV}$.

To estimate the achievable statistical precision of the top-quark mass determination, we perform a binned likelihood analysis of the $\gamma Z$ invariant mass distribution, assuming an integrated luminosity of $\mathcal{L}=3~\mathrm{ab}^{-1}$. The invariant mass range from 330 to 350 GeV is divided into 20 bins of 1 GeV width. Assuming that the event counts in individual bins follow independent Poisson distributions, we construct the likelihood function
\bea
L(m_t)=\prod_{i=1}^{20}
\frac{\mu_i(m_t)^{N_i}}{N_i!}
e^{-\mu_i(m_t)},
\eea
where $\mu_i(m_t)=B_i+S_i(m_t)$ is the expected number of events in the $i$-th bin, with $S_i(m_t)=\mathcal{L}\sigma_i^{gg}(m_t)$ and 
$B_i=\mathcal{L}\sigma_i^{q\bar q}$ denoting the expected signal and background yields, respectively.

We use the expected event yields for a reference top-quark mass of $m_t^\ast=172.5~\mathrm{GeV}$ as the Asimov data set, i.e., $N_i=\mu_i(m_t^\ast)$. The Fisher information is evaluated from the curvature of the log-likelihood function at the reference mass,
\bea
I(m_t^\ast)=
-\left.
\frac{\partial^2\ln L(m_t)}{\partial m_t^2}
\right|_{m_t=m_t^\ast}.
\eea
The resulting expected statistical uncertainty in the top-quark mass reads
\bea
(\Delta m_t)_{\gamma Z}=\frac{1}{\sqrt{I(m_t^\ast)}}
\simeq2.7~\mathrm{GeV}.
\eea
This result illustrates the statistical sensitivity of the threshold structure in the $\gamma Z$ invariant mass distribution for determining the top-quark mass at the HL-LHC.

\begin{figure}[tb]
\begin{center}
\includegraphics[width=10cm]{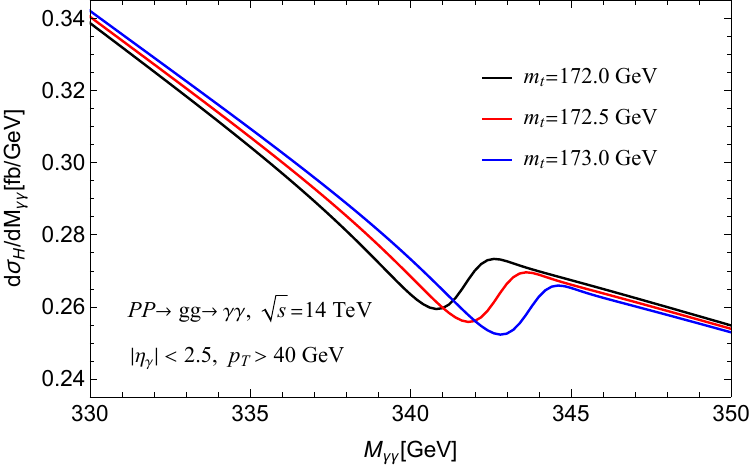}
\end{center}
\caption{Invariant mass distributions for $pp\to gg\to \gamma \gamma$ for $m_t=172.0, 172.5 , 173.0~{\rm GeV}$. }
\label{fig_01}
\end{figure}

For comparison, we perform an analysis for the $gg\to\gamma\gamma$ process assuming a
similar setting. (See Fig.~\ref{fig_01}.)
The estimated statistical accuracy of the top-quark mass determination reads 
\begin{align}
(\Delta m_t)_{\gamma\gamma} =\frac{1}{\sqrt{I(m_t^\ast)}}=0.7~{\rm GeV}
\end{align}
with $\sigma_{gg\to \gamma\gamma} = 5.7 ~{\rm fb}$
and $\sigma_{q\bar{q}\to \gamma\gamma} = 42 ~{\rm fb}$
in the invariant mass range $330~\mathrm{GeV}\leq M_{\gamma \gamma}\leq350~\mathrm{GeV}$.
The smaller statistical uncertainty in the $\gamma\gamma$ channel 
\textcolor{black}{compared to the $\gamma Z$ channel}
is due to the lower background and the more pronounced threshold structure.
In comparison to the analysis in \cite{Kawabata:2016aya},
we have assumed that the normalization and shape of
the background cross section 
(approximated by the tree-level cross section $\sigma_{q\bar{q}\to \gamma\gamma}$)
are known, which leads to a smaller error estimate.
Our method for the estimates explained above should be theoretically clear,
although it assumes fairly ideal settings.
Both estimates are purely statistical, assuming known signal and background templates 
apart from $m_t$, and do not include the effects of $Z$-boson branching fractions (where applicable),
detection efficiencies, finite mass resolution, or systematic uncertainties.

As ancillary files to this paper, we give numerical tables of the Coulomb-enhancement
part of the amplitude,
$M_{t,{\rm EFT}}^{\rm Coulomb}$, for each helicity
combination as a function of $\sqrt{\hat{s}}$ and $\cos\theta_{gZ}$.
Together with eq.~\eqref{eq:M_t,pot-1loop} and Fig.~\ref{Fig:HelicityAmp-gamma-Z-invmass-dep},
they should be useful to implement the toponium resonance effects
in the amplitude for $gg \to \gamma Z$ by appropriately
adjusting the phase convention of the amplitude.
They can be used, for instance, in developing an MC generator for 
an analysis of this process under realistic experimental conditions.
For readers' convenience, we also provide similar numerical tables for $gg \to \gamma\gamma$.
The LO toponium effects can be included similarly after replacing
$C_{\gamma Z}$ in eq.~\eqref{eq:M_t,EFT-Coulomb}
by $C_{\gamma\gamma}=e^2Q_t^2\, \delta_{{\lambda_1}{\lambda_2}}\,\delta_{{\lambda_3}{\lambda_4}}$.
Furthermore, we give a Mathematica program for computing the Green functions
$G(\vec{x};E)$ and $\overline{G}(0;E)$.

As we have seen,
in principle the process $gg \to \gamma Z$
has a potential to reveal interesting properties of the toponium resonances,
although we may have to await developments in the technology to reconstruct the $Z$ momentum accurately
from its hadronic decay
products at the LHC~\cite{CMS:2020poo,Qu:2022mxj,Altakach:2026gdg},
or alternatively a huge sample at the future circular collider (FCC)~\cite{FCC:2018vvp,FCC:2025lpp,Schulte:2025pgs}.
We provided the necessary theoretical basis to implement the toponium resonance
effects in the amplitude for this process at LO.
For a more realistic analysis, we should, for instance, take into account ISR
effects, detector effects, etc., which is beyond the scope of
the current paper.

In summary, we have constructed a threshold-improved description of $gg\to\gamma Z$ by 
incorporating Coulomb-resummed toponium effects into the one-loop amplitude. 
We have presented the resulting helicity amplitudes and numerical ingredients, including a code for 
evaluating the non-relativistic Green function. 
The polarization dependence provides an additional feature that can be explored in future studies. 
We assessed briefly the potential of this process for the top-quark mass determination in relation to
the $gg\to\gamma\gamma$ process.
These results are intended to facilitate the implementation of toponium effects in Monte Carlo 
simulations and their subsequent phenomenological investigation.
\\
\\
{\it Note added:}
While writing this paper, we learned that the program code for the
$gg \to \gamma\gamma$ cross section in the $t\bar{t}$ threshold region developed in
\cite{Kawabata:2016aya}
and that of the toponium event generator 
for the $t\bar{t}$ final state developed in \cite{Sumino:2010bv}
have just been made public.\footnote{
https://github.com/hiroshiyokoya/top-mass-from-diphoton-spectrum
and \\
https://github.com/hiroshiyokoya/toponium-event-generator
}
We thank H.~Yokoya for providing this information.

\section*{Acknowledgement}
This work was supported in part
by JSPS KAKENHI Grant Numbers 
JP23K03404 and JP25K07325.

\bibliographystyle{elsarticle-num} \bibliography{ref}

%
%
%




\end{document}